\documentclass{article}

\usepackage{PRIMEarxiv}

\usepackage[utf8]{inputenc} % allow utf-8 input
\usepackage[T1]{fontenc}    % use 8-bit T1 fonts
\usepackage{hyperref}       % hyperlinks
\usepackage{url}            % simple URL typesetting
\usepackage{booktabs}       % professional-quality tables
\usepackage{amsfonts}       % blackboard math symbols
\usepackage{nicefrac}       % compact symbols for 1/2, etc.
\usepackage{microtype}      % microtypography
\usepackage{lipsum}
\usepackage{fancyhdr}       % header
\usepackage{graphicx}       % graphics
\graphicspath{{media/}}     % organize your images and other figures under media/ folder

\usepackage{amsmath,amssymb,amsfonts}
\usepackage{algorithmic}
\usepackage{graphicx}
\usepackage{subcaption}            % modern replacement for subfigure
\usepackage{textcomp}
\usepackage{xcolor}
\def\BibTeX{{\rm B\kern-.05em{\sc i\kern-.025em b}\kern-.08em
    T\kern-.1667em\lower.7ex\hbox{E}\kern-.125emX}}

\title{Dynamic Asynchronous Controller for Integrated Photonic Networks: Introducing CLAP}

\author{Felipe Gohring de Magalhaes \\
contact: felipe-2.gohring-de-magalhaes@polymtl.ca \\
Polytechnique Montreal
}

\begin{document}
\maketitle

\begin{abstract}
With the increasing core counts in chip multiprocessors (CMPs), traditional electrical networks-on-chip (eNoCs) are facing limitations in energy efficiency, bandwidth, and scalability. Optical integrated networks (OINs) have emerged as a promising alternative, offering high bandwidth, low energy consumption, and native support for broadcast communication. However, the effectiveness of OINs is often constrained by the latency and complexity of their control planes, especially in large-scale systems. This paper introduces CLAP, a fully decentralized, asynchronous control mechanism designed to overcome these challenges. CLAP leverages a modular, clockless architecture based on click elements to enable low-latency, scalable routing without the need for global synchronization. Simulation and synthesis results confirm CLAP’s high performance and low overhead, demonstrating its suitability for high-performance OINs across a range of network sizes.
\end{abstract}

% keywords can be removed

\section{Introduction}
With the rise of chip multiprocessors (CMPs), ensuring efficient inter-core communication has become a fundamental design objective. Traditional bus-based architectures have proven insufficient in meeting the performance demands of modern multi-core systems, leading to the adoption of electrical networks-on-chip (eNoCs) as a more scalable interconnection solution \cite{1579859}. While eNoCs offer superior data transfer capabilities compared to shared bus systems, their reliance on metallic links introduces new limitations as core counts scale upward. Specifically, issues such as excessive energy consumption, bandwidth constraints, increased transmission latency, and limited scalability begin to hinder overall system efficiency \cite{optical_low_power}. In addition, the point-to-point communication model used in eNoCs tends to intensify contention for data paths—particularly between distant cores—ultimately degrading performance and further stressing power budgets. 

In the pursuit of more advanced communication frameworks for CMPs, two emerging approaches have garnered significant attention: optical integrated networks (OINs) and three-dimensional (3D) die stacking \cite{5200638,oin_why_2}. OINs, in particular, offer substantial improvements in bandwidth and data throughput, alongside more energy-efficient transmission, as measured in joules per bit \cite{9228515, 8367741}. A key strength of OINs also lies in their physical architecture. Unlike electrical NoCs, which primarily rely on localized point-to-point (P2P) connections that simplify design but hinder scalability in shared-resource environments, OINs support native broadcast communication. This inherent capability positions them as a strong fit for evolving multiprocessor systems that demand high interconnect flexibility and performance \cite{optical_broadcast}.

Although optical integrated networks offer substantial advantages for chip multiprocessor architectures, their effectiveness is frequently limited by the efficiency of the control plane \cite{optics_are_real_2}. In CMPs utilizing OINs—typically based on circuit-switched architectures—establishing a communication path requires configuring multiple photonic elements, such as optical switches, to form a complete end-to-end route. This configuration process is managed by an electronic controller, which becomes a performance bottleneck if it introduces excessive latency. Slow controller response times can severely delay connection setup, thereby undermining the inherent speed advantages of optical communication. Many of the existing designs either suffer from prolonged setup delays or are burdened by complex architectures that hinder scalability and practical adoption \cite{5447810,Li}. Although several low-latency control schemes have been proposed \cite{fei, 8345961}, these are typically constrained to small-scale deployments (fewer than 64 nodes) or still exhibit latency figures exceeding 100~ns, which remains a limiting factor for high-performance OINs.

Furthermore, most existing control mechanisms are tightly coupled to specific network architectures or topologies, reducing their versatility across diverse system configurations. While these specialized designs may yield optimized performance within their intended context, the evolving landscape of interconnect technologies increasingly demands modular, decoupled architectures—separating application, control, and physical layers—to ensure broader adaptability \cite{huawei_wp,ericsson_wp}. 

In this study, we present CLAP, a fully decentralized and asynchronous network control mechanism designed to improve scalability while maintaining minimal latency. CLAP employs a modular architecture based on click elements for synchronization, paired with lightweight, distributed routing units that operate without reliance on a global clock \cite{async19clickdesign}. By embracing a clockless design paradigm, CLAP achieves high scalability—capable of supporting routing operations across networks of arbitrary size—while maintaining exceptionally low timing overhead. This architecture enables efficient, real-time control without the performance penalties typically associated with synchronization in distributed environments.Synthesis and simulation results confirm CLAP’s high performance, demonstrating both its low-latency operation and strong scalability. These findings highlight CLAP’s ability to deliver efficient network control with minimal overhead.

\section{Basic Concepts and Background}
\label{sec:basic}
Optical integrated networks (OINs) are widely recognized for their ability to support exceptionally high data transmission rates. Unlike traditional electrical interconnects, which rely on metal wiring, OINs transmit information via optical carriers through specialized structures such as optical waveguides. A typical optical interconnect architecture is composed of several fundamental building blocks, including waveguides, optical modulators, laser sources (either on-chip or off-chip), optical switches, filters, and photodetectors \cite{Mahdi_Survey}. In this architecture, waveguides function as the optical counterpart to electrical wires, providing a medium for routing and propagating light-based signals across the network. Modulators are responsible for encoding electronic digital data onto optical signals, while switching elements determine the transmission paths across the network fabric. Optical filters enable wavelength selectivity, isolating specific channels based on their design characteristics. Photodetectors perform the final stage in the communication chain, converting received optical signals back into electronic form.

In the scope of this work, the emphasis is placed specifically on the mechanisms for routing and network access control. As such, detailed discussions on laser sources, modulators, and photodetectors fall outside the primary focus. For readers seeking a comprehensive overview of optical interconnect technologies in CMPs, a detailed survey can be found in \cite{Mahdi_Survey}.

\subsection{Optical Switching}
\label{sec:mzi}
Switching functionality in optical integrated networks (OINs) is typically realized using two primary photonic devices: microresonators (MRs) and Mach–Zehnder Interferometers (MZIs) \cite{8036188}. MRs, for instance, can function as passive, wavelength-selective filters capable of isolating a specific channel from a wavelength-division multiplexed (WDM) input \cite{704609}. These devices are valued for their compact footprint and energy-efficient operation. However, despite these advantages, MZIs offer greater robustness and exhibit higher tolerance to fabrication-induced process variations \cite{JLT_Mahdi}. Owing to their stability and reliability, MZIs are adopted in this work as the preferred switching technology for validation purposes.

\subsection{Control Techniques in OINs}

In an optical integrated network (OIN), the controller manages network access and routing by considering factors like link contention, faults, and path availability. It configures each switching element—based on Mach–Zehnder Interferometers (MZIs)—to direct signals along desired paths.

Various multiplexing strategies support access and routing. Time-division multiplexing (TDM) divides transmission into time slots, each assigned to an input IP block \cite{tdm}. Slot duration and data volume can be static or dynamic, based on priority and service needs.

Path-division multiplexing (PDM), used in a circuit-switched (CS) model, assigns unique routes for each session. Dynamic routing activates only necessary nodes, making it ideal for 3D die-stacked systems \cite{stacking}. Its deterministic nature ensures predictable latency and efficient isolation.

Wavelength-division multiplexing (WDM) splits bandwidth into sub-channels using different optical wavelengths, allowing concurrent transmissions \cite{fdm}. It’s effective when multiple IP cores compete or when a single IP transmits without contention, maximizing parallelism and bandwidth use \cite{6171943}.

The CLAP architecture combines TDM and PDM for optimized control. TDM handles arbitration, while PDM enables dynamic circuit-switched routing. This hybrid model enhances the performance and scalability of OINs.

\subsection{Click elements}
Click async elements are components used to build asynchronous circuits based on a two-phase bundled-data handshaking protocol \cite{async19clickdesign}. Their general functionality is to manage data flow without relying on a global clock, using transitions (rather than signal levels) to indicate data transfer. These elements—composed of combinatorial logic and edge-triggered flip-flops—facilitate the construction of static data-flow structures that can operate reliably in an asynchronous environment. The primary goal of click async elements is to simplify the design and prototyping of asynchronous circuits on FPGAs. Their phase-decoupled design allows for the creation of flexible circuits, including rings with an arbitrary number of tokens, which is crucial for implementing recursive or iterative processes. Key benefits include reduced power consumption (by avoiding clock distribution), improved modularity, and the ability to match delays explicitly, making them easily integrated with other designs. CLAP integrates click elements on each interface for synchronization purposes. 
\label{sec:click}

\section{Related Work}\label{sec:soa}   

Ideally, the control unit of an optical integrated network (OIN) should operate independently of the network’s physical architecture or device-specific features, such as switch types. In such a design, the controller would be topology-agnostic and modular, allowing seamless integration across various network configurations. However, most existing control solutions remain tightly coupled to specific network topologies, limiting their applicability and performance optimization to the architectures for which they were originally designed.

For example, the work presented in \cite{6423208} employs a path-division-based control scheme using a dimension-order routing algorithm at the electrical layer to configure optical paths. A similar approach appears in \cite{6629326}, which also utilizes path-division multiplexing (PDM). Their control mechanism achieves an estimated latency of approximately 3.5ns in an 8$\times$8 mesh topology when operating with peripheral frequencies of 5GHz. A hybrid electro-optical control architecture is proposed in \cite{6391870}, where optical switching components handle data transmission through PDM, while electrical switching units support packet switching to complete the circuit setup. In scenarios of high contention within the optical layer, the electrical path is employed as an alternative communication route.

In contrast, the controller introduced in \cite{6316424} is based on wavelength-division multiplexing (WDM), where each input/output (I/O) port is allocated a dedicated wavelength, thereby eliminating the need for arbitration. Expanding on this idea, \cite{6171943} integrates wavelength selection with spatial routing, combining WDM with PDM to improve flexibility and efficiency.

Other control strategies adopt different paradigms. For instance, an asynchronous control mechanism supporting variable-length packet switching is presented in \cite{4350172}. In this scheme, each intellectual property (IP) core is assigned a unique label corresponding to its output fiber. As a message traverses the network, it is temporarily delayed at each node while the routing decision is computed by the electrical control unit. Lastly, a multicast-capable scheduling approach is described in \cite{4458026}, where control is performed using a weight-based arbiter (WBA) alongside a time-division multiplexing (TDM) scheme within input-queued switching elements.

The work in \cite{eu_cl_2016} introduced a control mechanism that leverages precomputed routing information stored in high-speed memory units, specifically look-up tables (LUTs). At design time, all potential communication paths between source and destination nodes are evaluated using the shortest-path-first (SPF) algorithm \cite{spf}, and the resulting routes are stored for immediate use during runtime. This design eliminates the need for on-the-fly route computation, significantly reducing control latency. However, its scalability is limited—this method is most effective in low-radix networks, where the number of possible communication pairs remains manageable. Building upon this concept, \cite{9806198} proposed a refined approach that similarly employs precomputed paths but introduces two key enhancements: the use of a Bloom filter as an auxiliary data structure and the distribution of routing data across smaller memory units co-located with network nodes. This distributed strategy aims to reduce the overall memory footprint and improve scalability by decentralizing control data. Nonetheless, the approach becomes increasingly complex as network size grows. The use of Bloom filters, while efficient in principle, introduces computational overhead when paired with more elaborate hashing schemes—ultimately hindering the performance benefits in larger systems.

In a separate effort, \cite{8345961} introduced a parallelized scheduler tailored for Clos-network-based switching elements. This design decomposes the scheduling logic into a three-stage pipeline consisting of output-port allocation, path routing, and configuration update. The pipeline structure allows for rapid request processing and reduced latency. Despite these performance benefits, the scheduler remains tightly coupled to the Clos network architecture and encounters scalability limitations due to the increased hardware complexity introduced by pipelining.

Additionally, \cite{1190215} proposed a contention-management mechanism that employs optical buffering through a multi-stage delay architecture. The system integrates wavelength-routing optical switches with electronically controlled optical delay lines to temporarily store data during periods of network congestion \cite{736577,811768,917489}. While the concept offers a theoretical solution for contention resolution, optical buffering remains a nascent and costly technology, rendering the approach currently inefficient and impractical for widespread deployment.

\begin{figure}[!t]
    \centering
    \includegraphics[width=0.95\linewidth]{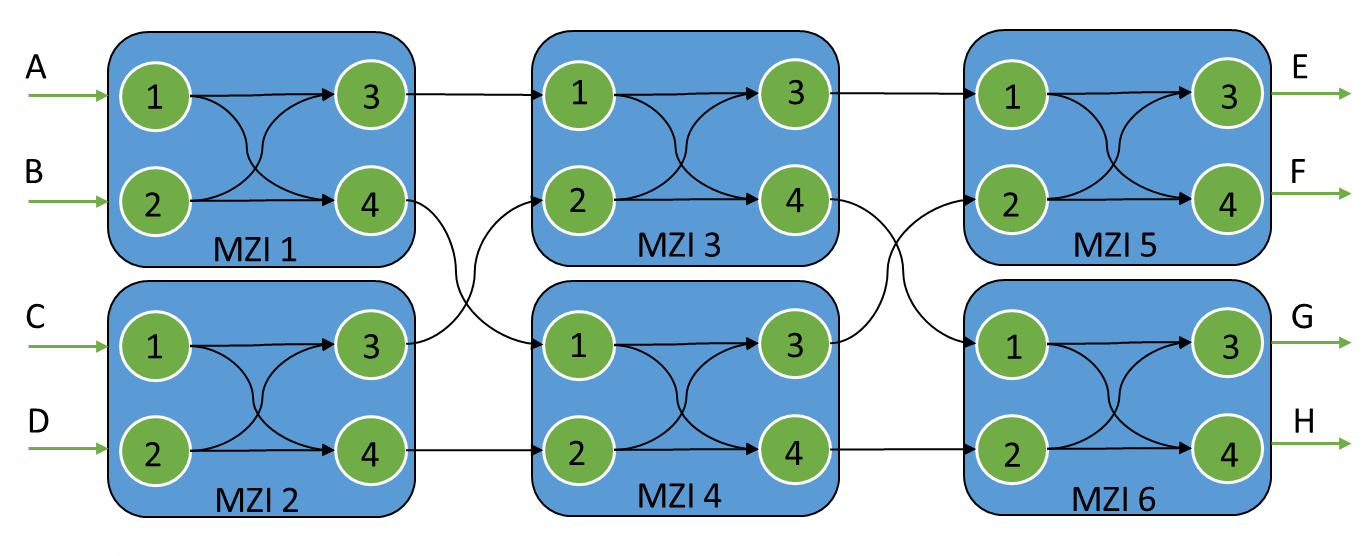}
    \caption{4$\times$4 Benes topology.}\vspace{-10 pt}
    \label{fig:benes}
\end{figure}

\section{Click-based Asynchronous Photonic (CLAP) Controller}
\label{sec:clap}
This section introduces the Click-based Asynchronous Photonic (CLAP) Controller — a network routing mechanism specifically developed for low-latency control in integrated photonic systems. CLAP utilizes a distributed, asynchronous architecture, where each silicon photonic (SiPh) processing node is equipped with four click elements that facilitate input and output synchronization. Bundled data signaling is employed at each I/O interface to support robust and efficient communication.

In CLAP’s architectural model, every network switch corresponds to a dedicated internal control node. These nodes interconnect through their respective input/output ports, forming the backbone of the routing fabric. As illustrated in Figure~\ref{fig:benes}, the controller is exemplified using a 4×4 photonic network based on a Benes topology, comprising six switching nodes built with Mach–Zehnder Interferometers (MZIs).

Each MZI-based switch includes two input ports (in\_1 and in\_2) and two output ports (out\_1 and out\_2), arranged in a crossbar configuration and governed by a control signal (port labels are omitted in the figure for simplicity). The switch behavior is determined by the value of this control signal: when set to 0 (BAR mode), in\_1 connects to out\_1 and in\_2 to out\_2; when set to 1 (CROSS mode), in\_1 connects to out\_2 and in\_2 to out\_1. This binary switching logic forms the foundation of CLAP’s photonic routing strategy.

To exemplify, if a connection is requested from input A to output F, the route would be:
\begin{enumerate}
    \item MZI 1, internal node 1 routed to internal node 3 (1.1 to 1.3), with a control signal 0 ;
    \item MZI 3, internal node 1 routed to internal node 3 (3.1 to 3.3), with a control signal 0, and;
    \item MZI 5, internal node 1 routed to internal node 4 (5.1 to 5.4), with a control signal 1.
\end{enumerate}

The CLAP controller digitally emulates the physical network topology to perform routing, with each photonic switch in the network represented as an independent control node within the CLAP system. This architectural mapping ensures that the CLAP controller comprises n nodes—each responsible for managing the routing behavior of a corresponding network node. The controller operates in a fully asynchronous manner, utilizing click-based delay elements for synchronization \cite{async19clickdesign}. Each I/O port within a CLAP node is equipped with one such element to coordinate communication. These components are built using phase-decoupled asynchronous logic and implement the two-phase bundled-data protocol to ensure reliable handshake-based data transfers under a static data-flow model.

Nodes, along with their upper and lower address ranges, are defined based on their position and the set of output nodes they can reach. These addresses are topology-dependent and vary according to the network’s structure. In multistage topologies like Benes, node addresses are assigned based on their column positions. In contrast, mesh-based topologies use a row-based addressing scheme, while tree-based topologies define addresses according to hierarchical layers.

Using the Benes topology illustrated in Figure \ref{fig:benes} as an example—and assigning output addresses as follows: E = 0, F = 1, G = 2, and H = 3—the upper and lower address bounds for each node are: Node 1: 0–3, Node 2: 0–3, Node 3: 0–3, Node 4: 0–3, Node 5: 0–1 and, Node 6: 2–3.

Routing in CLAP is initiated when a transmission request is issued. This request propagates through the controller nodes, mirroring the underlying topology, and is forwarded hop-by-hop toward the target node. If the route is successfully resolved and reaches the destination, the path is validated. Otherwise, if a dead-end is encountered—due to a busy node or unavailable route—the request is returned with a failure notification. In both scenarios, the backward transmission carries status information, indicating whether the route reservation was successful.

\begin{figure}[!t]
    \centering
    \includegraphics[width=0.75\linewidth]{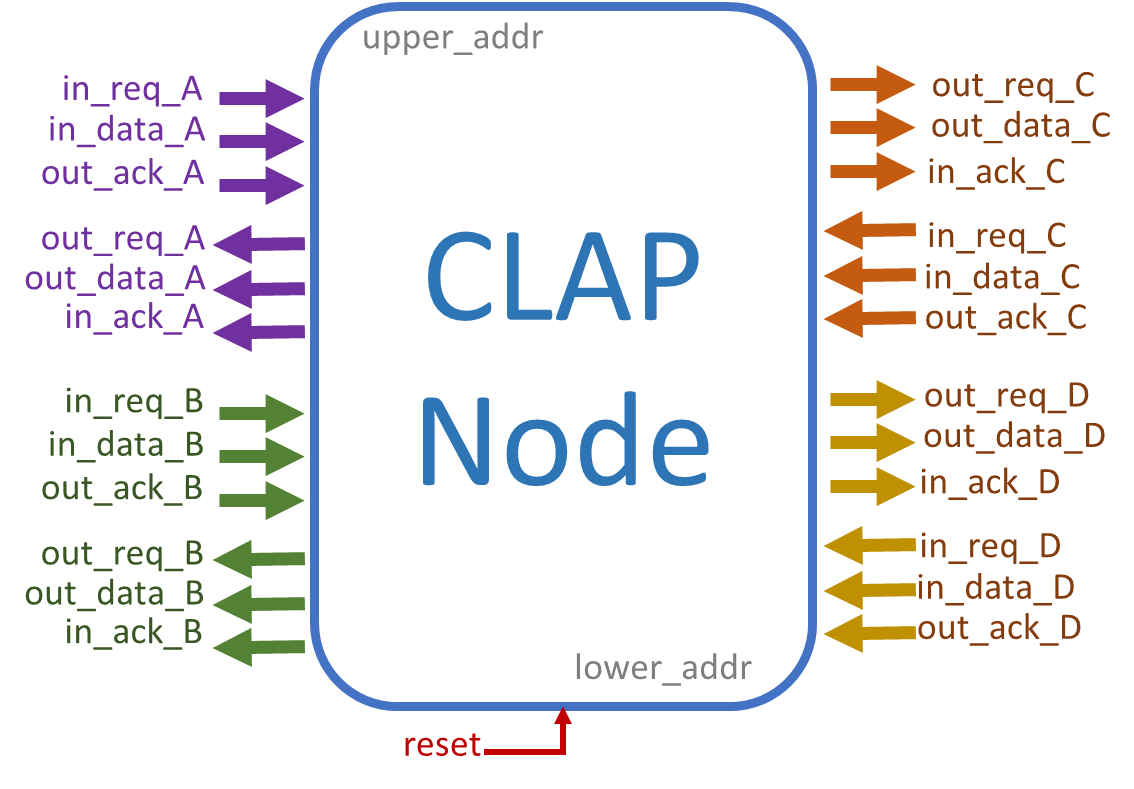}
    \caption{CLAP node interfaces.}\vspace{-10 pt}
    \label{fig:clap}
\end{figure}

Each CLAP control node exposes the following bidirectional I/O signals, as illustrated in Figure \ref{fig:clap}:
\begin{itemize}
    \item req\_*: A 1-bit signal indicating a forward or backward transmission request;
    \item ack\_*: A 1-bit acknowledgment signal confirming receipt of the corresponding request, and;
    \item data\_*: A multi-bit signal carrying routing metadata. During the forward traversal, it includes a start/end flag along with the destination address. During the return phase, it holds a confirmation or deadlock flag, along with the routing path. The exact bit width of this signal is defined by the design parameter.
\end{itemize}

In CLAP, routing decisions are made dynamically based on the packet’s destination address and the current location of the control node, following a packet-switching model. Each input and output port within the network is assigned a unique identifier (e.g., input A is address 0, input B is address 1, and so forth). Every node maintains a range of reachable addresses—referred to as upper and lower bounds—corresponding to the destinations accessible through each of its I/O interfaces.Using this addressing model, each node determines the appropriate switching configuration—either BAR or CROSS—based on whether the destination address falls within its upper or lower range. The routing request is then propagated to the next control node in the path. This process continues until the destination is reached or a dead-end is encountered, at which point the routing messages retrace the path backward, carrying success or failure information. Routing conflicts may arise in several scenarios. Common cases include: multiple inputs attempting to access the same output, an unreachable destination, or conflicting configuration requirements for the same switch (e.g., in\_1 requires a BAR configuration while in\_2 simultaneously requests a CROSS). To handle such contention, CLAP employs a two-level round-robin (RR) arbitration mechanism.

\begin{figure}[!t]
    \centering
    \includegraphics[width=0.95\linewidth]{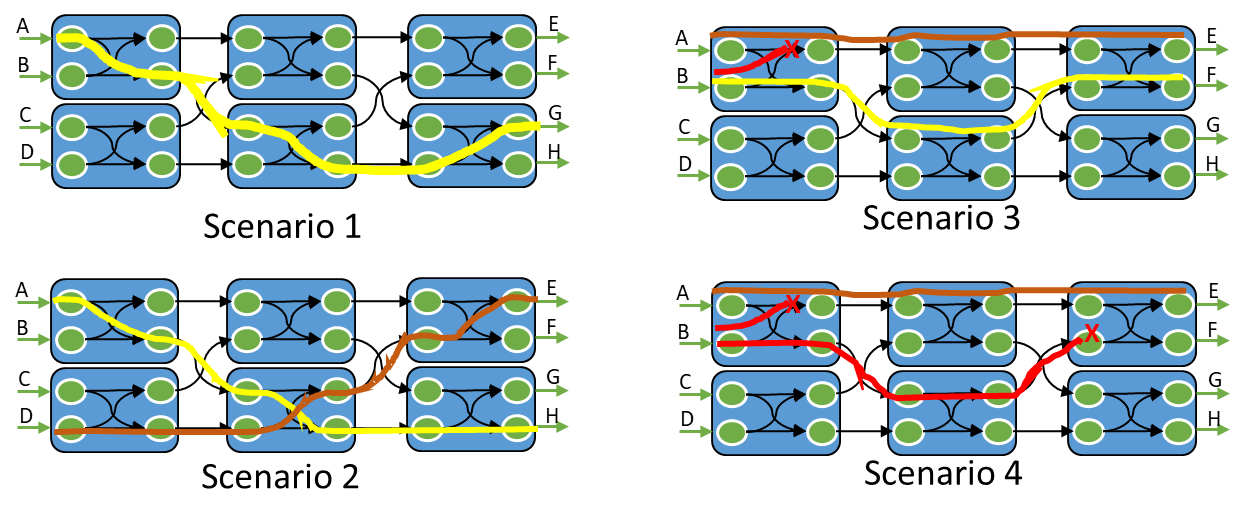}
    \caption{CLAP executing scenarios exemplification.}\vspace{-10 pt}
    \label{fig:scenarios}
\end{figure}

At the first level, arbitration occurs within the control node itself. The node grants routing rights to the input port with the highest priority, configuring the switch accordingly. If the second port's request cannot be honored at the current node, it is still forwarded in the hope that an alternate route may be resolved deeper in the network. Priority among ports is determined using a circular FIFO strategy, where the port that wins arbitration is demoted to the end of the priority queue, ensuring fairness over time.

The second RR level is applied across I/O interfaces when multiple network endpoints—such as ports A and B from Figure~1—are in conflict and the local node cannot resolve the contention. In this case, the port with higher global priority is granted access, and subsequently rotated to the back of the queue, while the remaining ports must defer their requests until a future arbitration cycle.

Building upon the topology shown in Figure~\ref{fig:benes}, Figure~\ref{fig:scenarios} presents a set of routing scenarios that demonstrate how the CLAP controller manages both local and global routing conflicts. Four distinct cases are illustrated to highlight the controller’s behavior under varying contention conditions.

\begin{itemize}
    \item In Scenario 1, a routing request originates from input port A and targets output port G. The path taken is as follows: nodes 1.1 → 1.4 → 4.1 → 4.4 → 6.2 → 6.3. Since no other requests are active in the network, the route is established without conflict or delay;
    \item Scenario 2 introduces simultaneous requests: one from input port A to output port H, and another from input port D to output port E. The respective routing paths are: A → H: 1.1 → 1.4 → 4.1 → 4.4 → 6.2 → 6.4 and D → E: 2.2 → 2.4 → 4.2 → 4.3 → 5.2 → 5.3. Despite the concurrency, there are no overlapping resources or configuration conflicts, allowing both paths to be routed successfully and concurrently;
    \item In Scenario 3, input port A requests output port E, while input port B simultaneously targets output port F. Initially, both routes attempt to traverse node 1.3, resulting in a configuration conflict at that node. CLAP's local round-robin arbitration mechanism resolves this by granting higher priority to port A, allowing it to retain the original path. Port B’s request is rerouted through an alternative node (1.4), successfully reaching its destination via a secondary path. The resulting routes are: A → E: 1.1 → 1.3 → 3.1 → 3.3 → 5.1 → 5.3 and B → F: 1.2 → 1.4 → 4.1 → 4.3 → 5.2 → 5.4. This scenario demonstrates CLAP’s ability to resolve local contention dynamically, ensuring both requests are ultimately fulfilled without global intervention, and;
    \item Scenario 4 presents a more complex conflict where both input ports A and B attempt to reach the same destination, output port E. In this case, the local arbitration logic is unable to resolve the conflict, as both requests compete for overlapping paths that cannot be reconfigured independently. As a result, CLAP escalates to its global round-robin arbitration mechanism. Here, input A—assigned higher global priority—is granted access, while input B is deferred. The established route for A is: 1.1 → 1.3 → 3.1 → 3.3 → 5.1 → 5.3. Input B’s request is delayed and retried in a subsequent arbitration cycle.
\end{itemize}

\begin{figure}[!t]
    \centering
    \includegraphics[width=\linewidth]{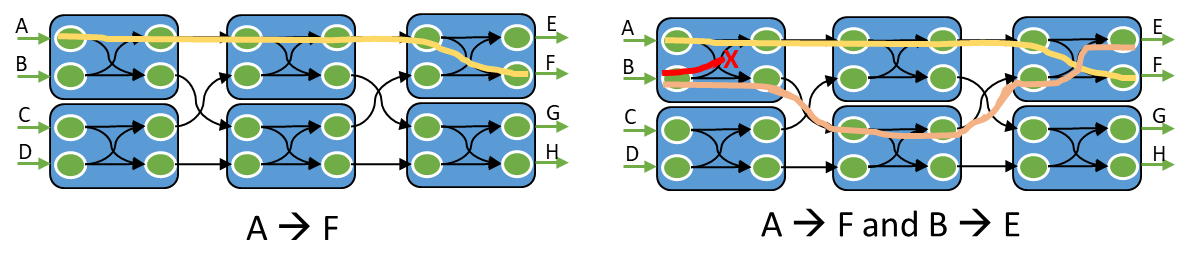}
    \caption{Busy lines example.}\vspace{-10 pt}
    \label{fig:busy}
\end{figure}

These scenarios collectively illustrate CLAP’s hierarchical arbitration strategy—first attempting local resolution through re-routing and, when necessary, escalating to global conflict management—to maintain high routing success rates while minimizing latency.

An essential feature of CLAP is its mechanism for managing busy lines to prevent communication disruption. Once a route is established, it must remain unchanged throughout the transmission period to ensure data integrity. Altering an active route could result in loss or corruption of in-flight data. Therefore, if a new routing request arrives while an ongoing transmission is still in progress, the system must avoid reconfiguring any node already engaged in that communication. Figure~\ref{fig:busy} illustrates this scenario using the Benes topology. Initially, input port A requests a connection to output port F. Since the route is available and free of contention, it is granted immediately, and data transmission begins. Shortly after, input port B initiates a request targeting output port E. To reach the destination, the routing logic at the relevant node attempts to apply a CROSS configuration. However, because this node is already in use—locked due to the ongoing transmission from input A—the new configuration cannot be applied.

In response, CLAP explores alternative routing paths. When the request from input B eventually reaches the destination node (e.g., node 5), it encounters another locked configuration due to the earlier route. However, in this case, no conflict arises since the requested configuration (CROSS) matches the current one. As a result, the node can support both transmissions without interruption. It is important to distinguish between conflict handling and busy-line handling in CLAP. Conflicts—such as multiple inputs competing for the same output—can be resolved using the controller’s round-robin arbitration mechanism. In contrast, busy-line scenarios cannot be arbitrated in this manner, as preempting or modifying an active route would interrupt the existing transmission. Thus, the only viable solution is to reroute the new request through an alternative path.

The final critical aspect of CLAP’s control mechanism is the initiation and termination of transmissions, both of which are managed through structured control data propagated along the routing path. During the forward transmission of a routing request, the in\_data signal carries the control payload. This payload includes two key elements: the destination address and a control bit—placed in the least significant position (little-endian format)—that indicates whether the transmission is starting (0) or ending (1).Once the routing decision has been made, the same data structure is used to communicate the result back to the source. If a valid route is successfully established, the data array returns with a leading 0 followed by the encoded routing path (i.e., the sequence of nodes traversed). Conversely, if routing fails—due to conflicts, unavailable paths, or busy nodes—the returned data begins with a 1, followed by "don’t care" bits, indicating that no valid path was found. To terminate an established connection, the input node sends a new in\_data word with the most significant bits encoding the destination address and the least significant bit set to 1 (end of transmission). This signal propagates back through the route, triggering each node to release its locked status. However, if a node is simultaneously involved in multiple active transmissions (i.e., shared by more than one input), it remains in a busy state until all associated transmissions are formally closed.

For example, if input A intends to initiate a transmission to output E, the request would be encoded as 0100—with the 0 indicating the start of transmission, and 100 representing the 3-bit binary address for output E. If the route is successfully allocated, the reply could be something like 0000010100, where the leading 0 confirms success and the subsequent bits encode the specific route through the network.

\begin{table}[!t]
\centering
\begin{tabular}{|l|c|c|c|c|c|c|}
\hline
\multicolumn{1}{|c|}{benchmark} & \textbf{min}  & \textbf{avg}   & \textbf{max}  & \textbf{s\_rate}  & \textbf{success\_r} & \textbf{all\_r}   \\ \hline
\textbf{all\_to\_all}           & \textit{36.0} & \textit{36.0}  & \textit{46.0} & \textit{98.1 \%}  & \textit{0.005 \%}   & \textit{5.4 \%}   \\ \hline
\textbf{all\_to\_one}           & \textit{36.0} & \textit{36.0}  & \textit{36.0} & \textit{100 \%}   & \textit{0.0 \%}     & \textit{0.0 \%}   \\ \hline
\textbf{broadcast\_b}           & \textit{36.0} & \textit{36.0}  & \textit{36.0} & \textit{100 \%}   & \textit{0.8 \%}     & \textit{0.8 \%}   \\ \hline
\textbf{broadcast\_s}           & \textit{36.0} & \textit{36.0}  & \textit{36.0} & \textit{57.5 \%}  & \textit{1.0 \%}     & \textit{127.8 \%} \\ \hline
\textbf{concurrent}             & \textit{36.0} & \textit{36.0}  & \textit{36.0} & \textit{50.0 \%}  & \textit{0.0 \%}     & \textit{150 \%}   \\ \hline
\textbf{conflict}               & \textit{36.0} & \textit{36.0}  & \textit{36.0} & \textit{100 \%}   & \textit{0.0 \%}     & \textit{0.0 \%}   \\ \hline
\textbf{converge\_mid}          & \textit{36.0} & \textit{36.0}  & \textit{36.0} & \textit{100 \%}   & \textit{0.0 \%}     & \textit{0.0 \%}   \\ \hline
\textbf{cross\_pairing}         & \textit{36.0} & \textit{36.0}  & \textit{36.0} & \textit{56.1 \%}  & \textit{0.0 \%}     & \textit{131.5 \%} \\ \hline
\textbf{diag\_\&\_edge}         & \textit{36.0} & \textit{36.0}  & \textit{36.0} & \textit{98.5 \%}  & \textit{0.0 \%}     & \textit{4.3 \%}   \\ \hline
\textbf{distant\_chain}         & \textit{36.0} & \textit{36.0}  & \textit{36.0} & \textit{98.5 \%}  & \textit{0.0 \%}     & \textit{6.0 \%}   \\ \hline
\textbf{pair\_chats}            & \textit{36.0} & \textit{36.0}  & \textit{36.0} & \textit{91.01 \%} & \textit{1.93 \%}    & \textit{28.7 \%}  \\ \hline
\textbf{hotspot}                & \textit{36.0} & \textit{36.0}  & \textit{36.0} & \textit{100 \%}   & \textit{0.0 \%}     & \textit{0.0 \%}   \\ \hline
\textbf{layered\_hotspot}       & \textit{36.0} & \textit{36.0}  & \textit{36.0} & \textit{100 \%}   & \textit{0.0 \%}     & \textit{0.0 \%}   \\ \hline
\textbf{manual\_test}           & \textit{36.0} & \textit{36.0}  & \textit{36.0} & \textit{100 \%}   & \textit{0.0 \%}     & \textit{0.0 \%}   \\ \hline
\textbf{multi\_service}         & \textit{36.0} & \textit{36.0}  & \textit{36.0} & \textit{100 \%}   & \textit{0.0 \%}     & \textit{0.0 \%}   \\ \hline
\textbf{pairwise\_chat}         & \textit{36.0} & \textit{36.0}  & \textit{36.0} & \textit{96.8 \%}  & \textit{0.2 \%}     & \textit{9.53 \%}  \\ \hline
\textbf{random}                 & \textit{36.0} & \textit{37.5}  & \textit{46.0} & \textit{100 \%}   & \textit{1.5 \%}     & \textit{15.3 \%}  \\ \hline
\textbf{request\_reply}         & \textit{36.0} & \textit{36.0}  & \textit{36.0} & \textit{100 \%}   & \textit{0.0 \%}     & \textit{0.0 \%}   \\ \hline
\textbf{round\_robin}           & \textit{36.0} & \textit{36.02} & \textit{46.0} & \textit{98.5 \%}  & \textit{0.2 \%}     & \textit{4.68 \%}  \\ \hline
\textbf{scatter\_gather}        & \textit{36.0} & \textit{36.0}  & \textit{36.0} & \textit{78.6 \%}  & \textit{0.1 \%}     & \textit{64.5 \%}  \\ \hline
\end{tabular}
\caption{Benchmark applications results.}\vspace{-10 pt}
\label{tab:results}
\end{table}

\section{Validation \& Results}
\label{sec:results}
CLAP performance was validated using an in-house Python simulator modeling the behavior of all components as described in Section \ref{sec:clap}. Additionally, CLAP was implemented in RTL and synthesized for the Xilinx Virtex V 330T FPGA. This synthesis provided per-node delay values used in timing simulations. Tests were performed using CLAP to route and arbitrate requests in Benes-like topologies, from 4 to 1024 I/O pairs—corresponding to 6 to 9728 nodes.

Synthesis results showed that a single CLAP node used 114 LUTs and 56 flip-flops. For comparison, \cite{9806198}\footnote{Chosen for comparison due to using the same FPGA target. It remains a relevant benchmark among other state-of-the-art designs.} reported 210 LUTs per node, highlighting CLAP's low area footprint and scalability. In terms of latency, Click interfaces averaged 1.6 ns, CLAP arbitration 1.0 ns, forward propagation 2.2 ns, and backpropagation 1.8 ns. Compared to \cite{9806198}, CLAP achieved lower latency. Moreover, as CLAP nodes rely solely on local handshakes and have no global clocking, network size does not affect local latency—unlike in \cite{9806198}, where increased network size led to clock-induced latency growth (e.g., from 3.7 ns in 4$\times$4 to 8.63 ns in 32$\times$32).

Table \ref{tab:results} summarizes latency metrics for a 1024$\times$1024 network under various benchmark scenarios, including all-to-all, all-to-one, and patterns like broadcast, scatter-gather, and converge-to-middle. Reported metrics include \textbf{min}, \textbf{ave}rage, and \textbf{max} latencies, as well as success rate (s\_rate), repeated success rate (success\_r), and average success including retries. Latency reflects the time from request reception to route acknowledgment. Success rate indicates the proportion of successful routing attempts. For example, in the concurrent scenario (where two inputs target the same output), a 50\% success rate is expected. Since no alternative route exists, success\_r is zero. However, the average success (including retries) may exceed 100\%—indicating that after an initial failure, the request succeeded in a subsequent attempt (e.g., 150\% reflects success on a second try).

\begin{figure}[!t]
    \centering
    \includegraphics[width=\linewidth]{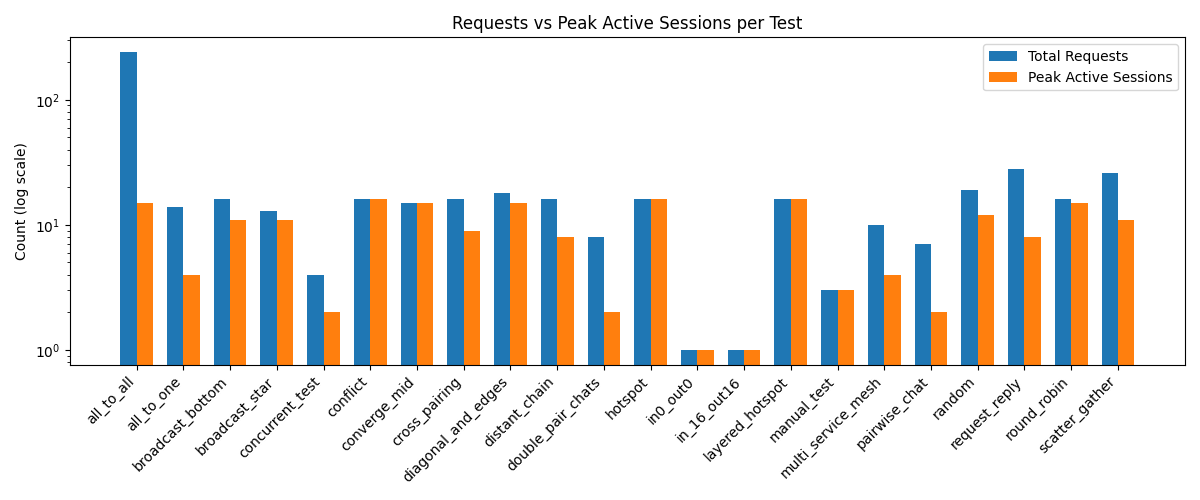}
    \caption{Relationship between incoming requests and successfully granted accesses.}\vspace{-10 pt}
    \label{fig:peak}
\end{figure}

Figure \ref{fig:peak} illustrates the relationship between incoming requests and successfully granted accesses (i.e., successful routing with positive acknowledgments) for a 1024$\times$1024 network. As shown, CLAP consistently finds valid routes, even under high traffic and contention. Failures typically occur in scenarios with output conflicts (e.g., concurrent requests targeting the same output) or excessive network congestion (e.g., all-to-all communication), where no valid path is immediately available due to parallel transmissions. 

\begin{figure*}[!t]
  \centering
  \begin{subfigure}{0.19\textwidth}
    \includegraphics[width=\linewidth]{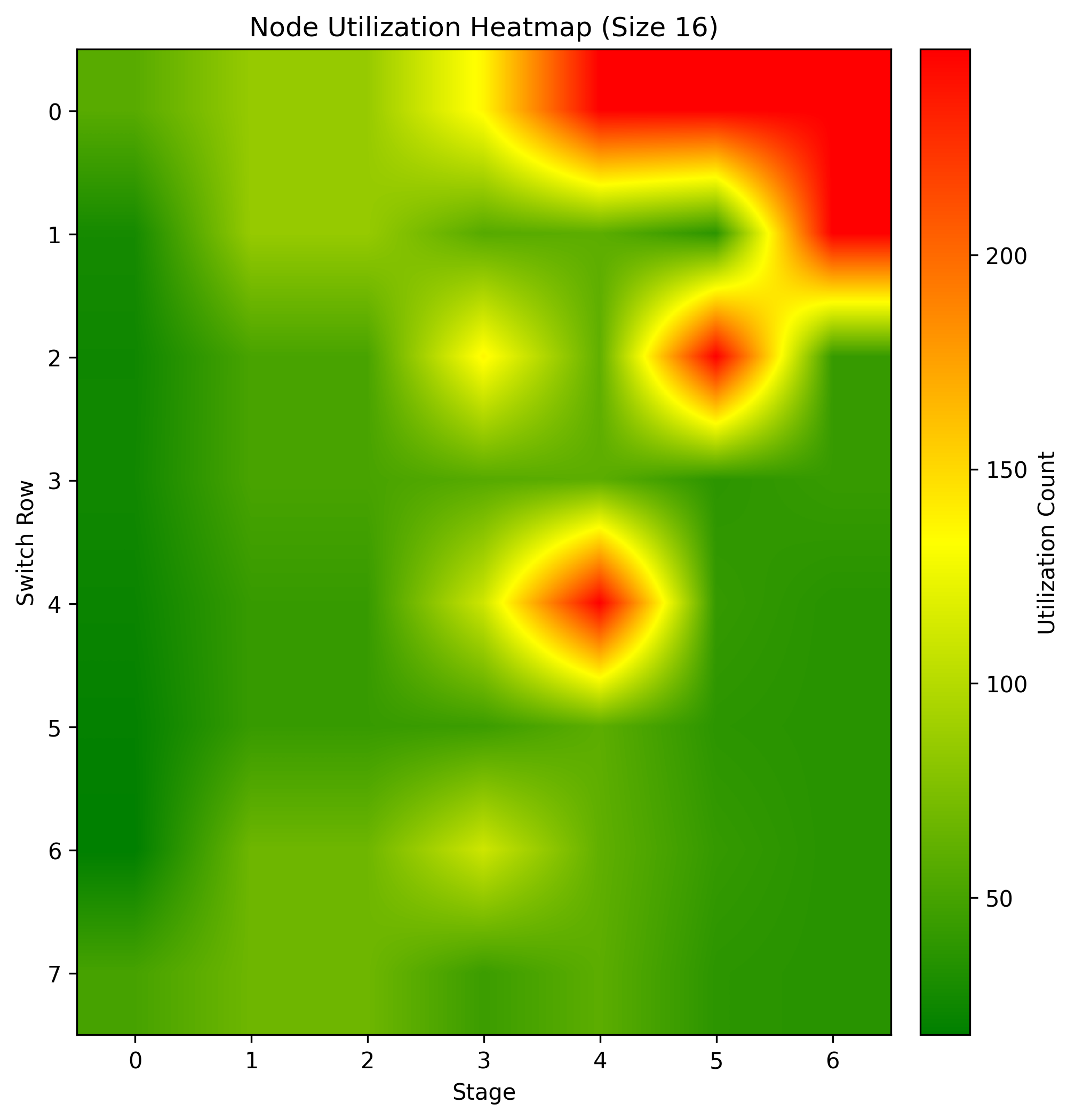}
    \caption{16$\times$16 topology}
  \end{subfigure}
  \hfill
  \begin{subfigure}{0.19\textwidth}
    \includegraphics[width=\linewidth]{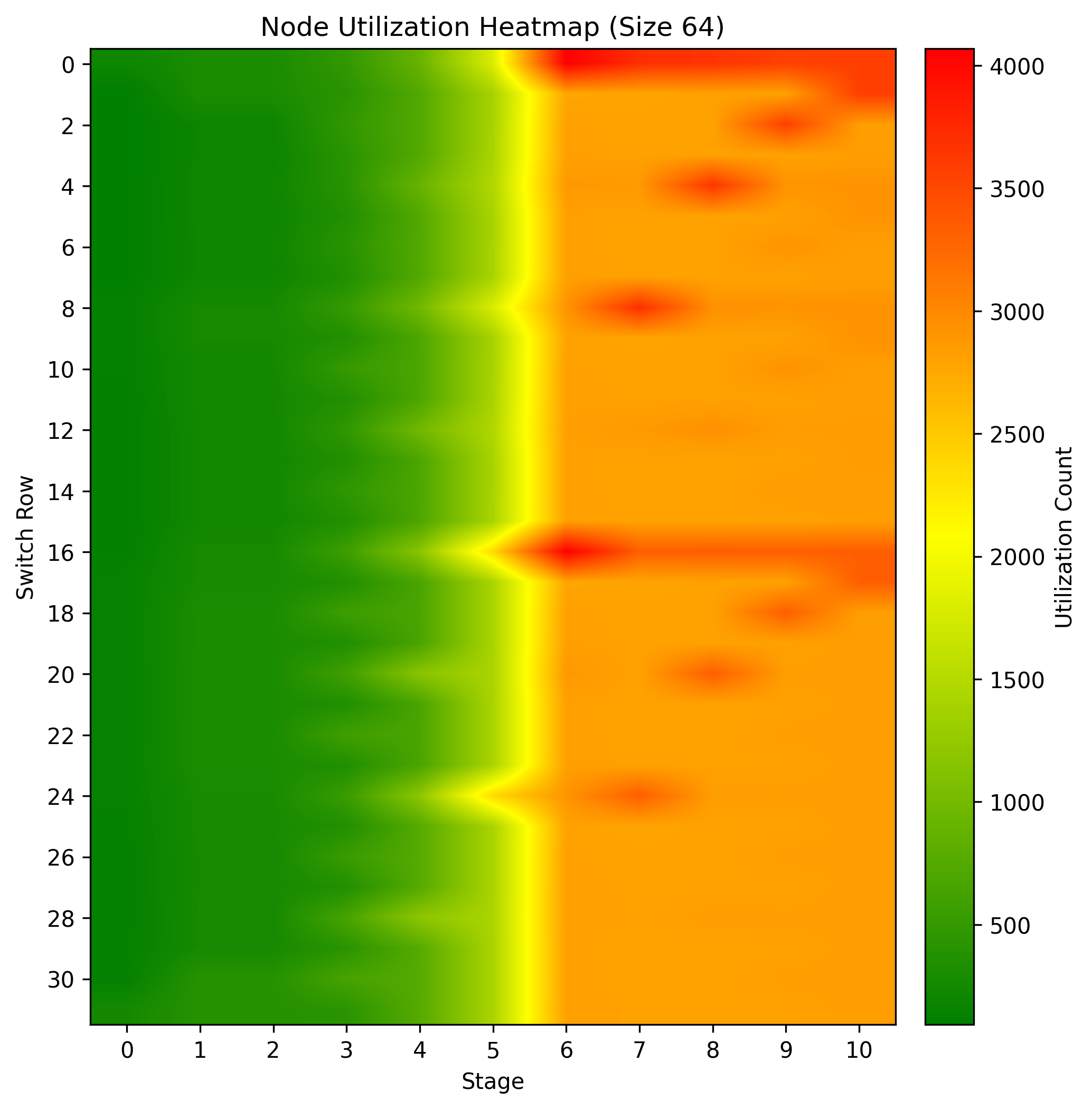}
    \caption{64$\times$64 topology}
  \end{subfigure}
  \hfill
  \begin{subfigure}{0.19\textwidth}
    \includegraphics[width=\linewidth]{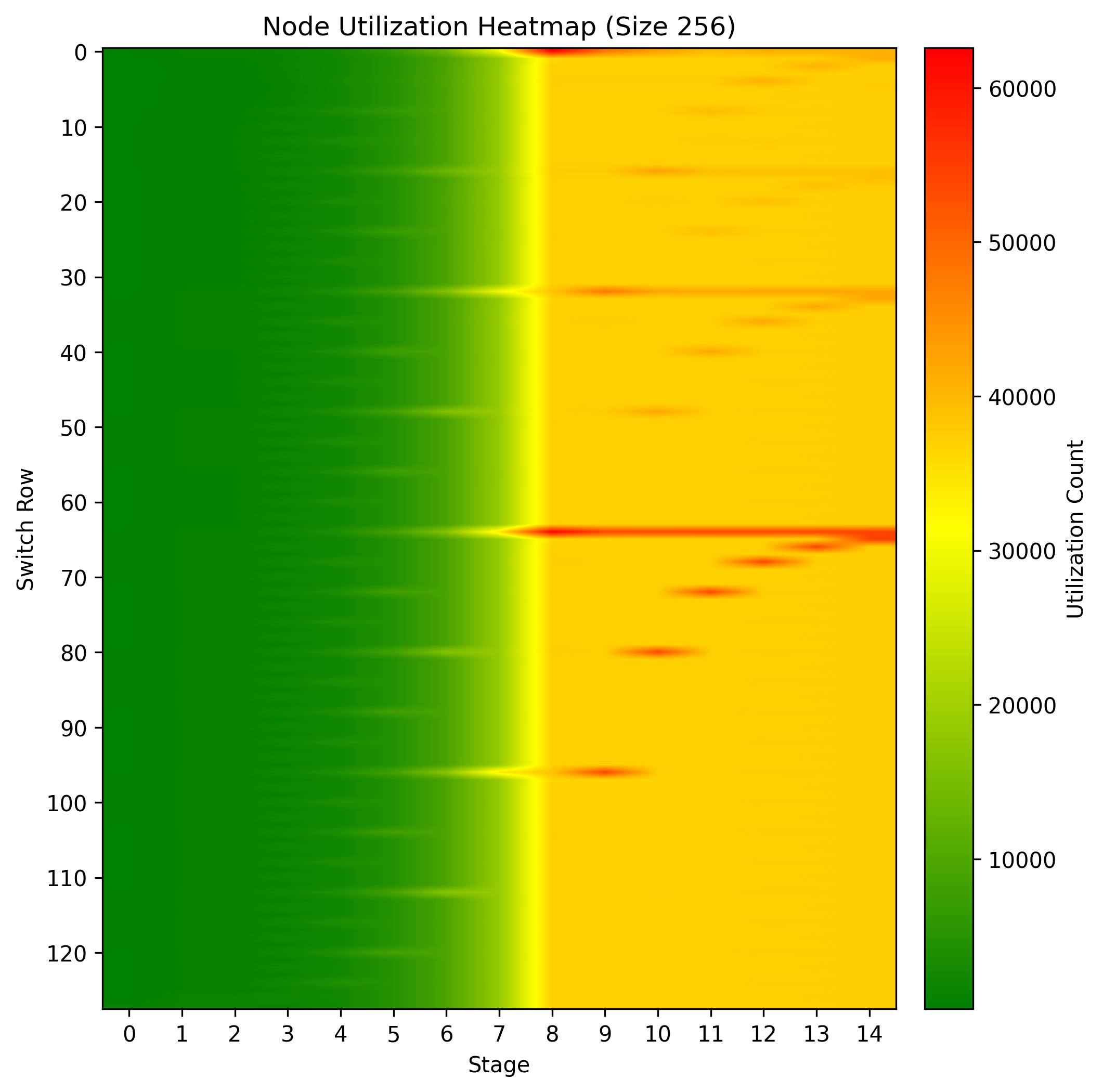}
    \caption{256$\times$256 topology}
  \end{subfigure}
  \hfill
  \begin{subfigure}{0.19\textwidth}
    \includegraphics[width=\linewidth]{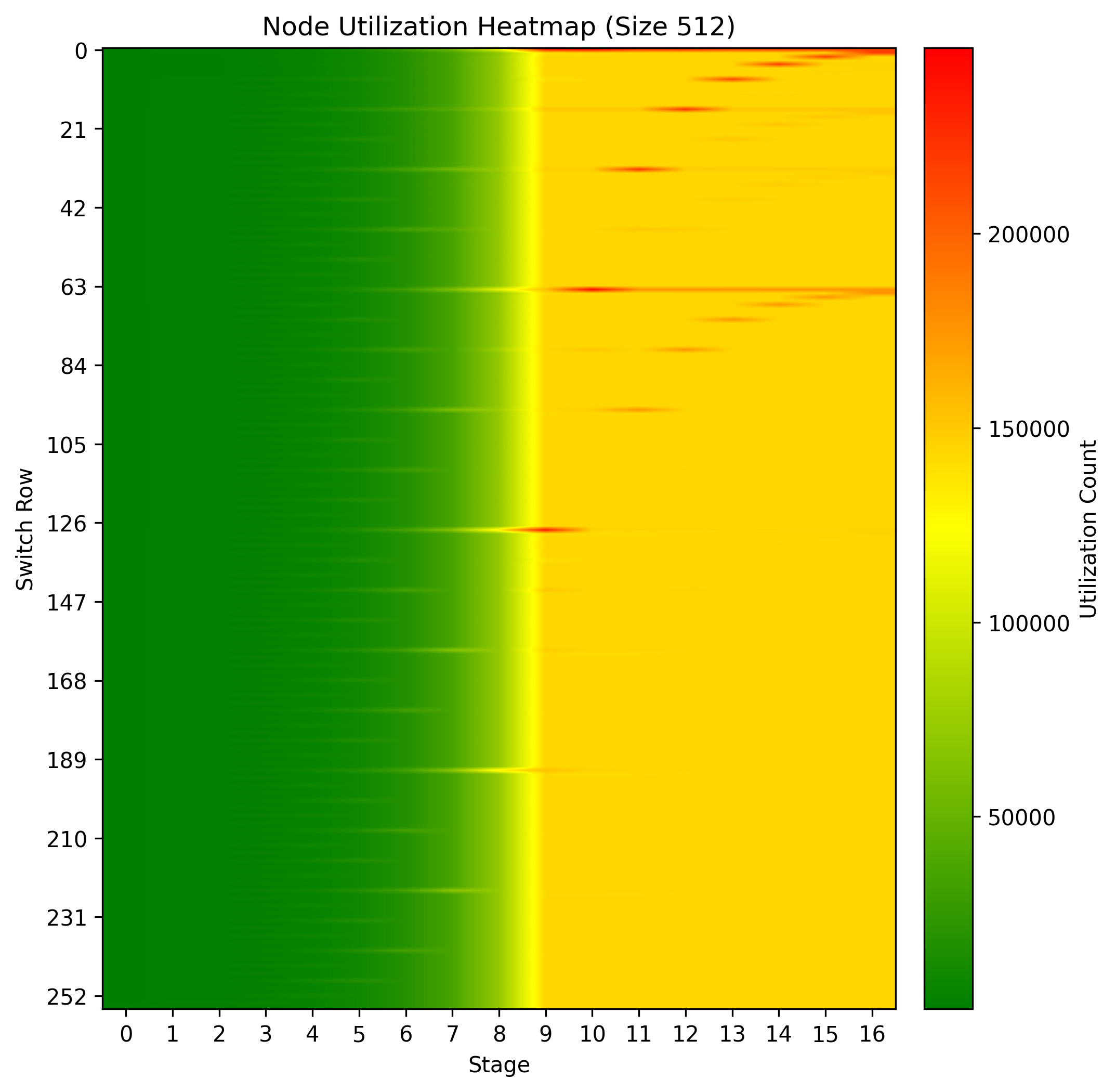}
    \caption{512$\times$512 topology}
  \end{subfigure}
  \hfill
  \begin{subfigure}{0.19\textwidth}
    \includegraphics[width=\linewidth]{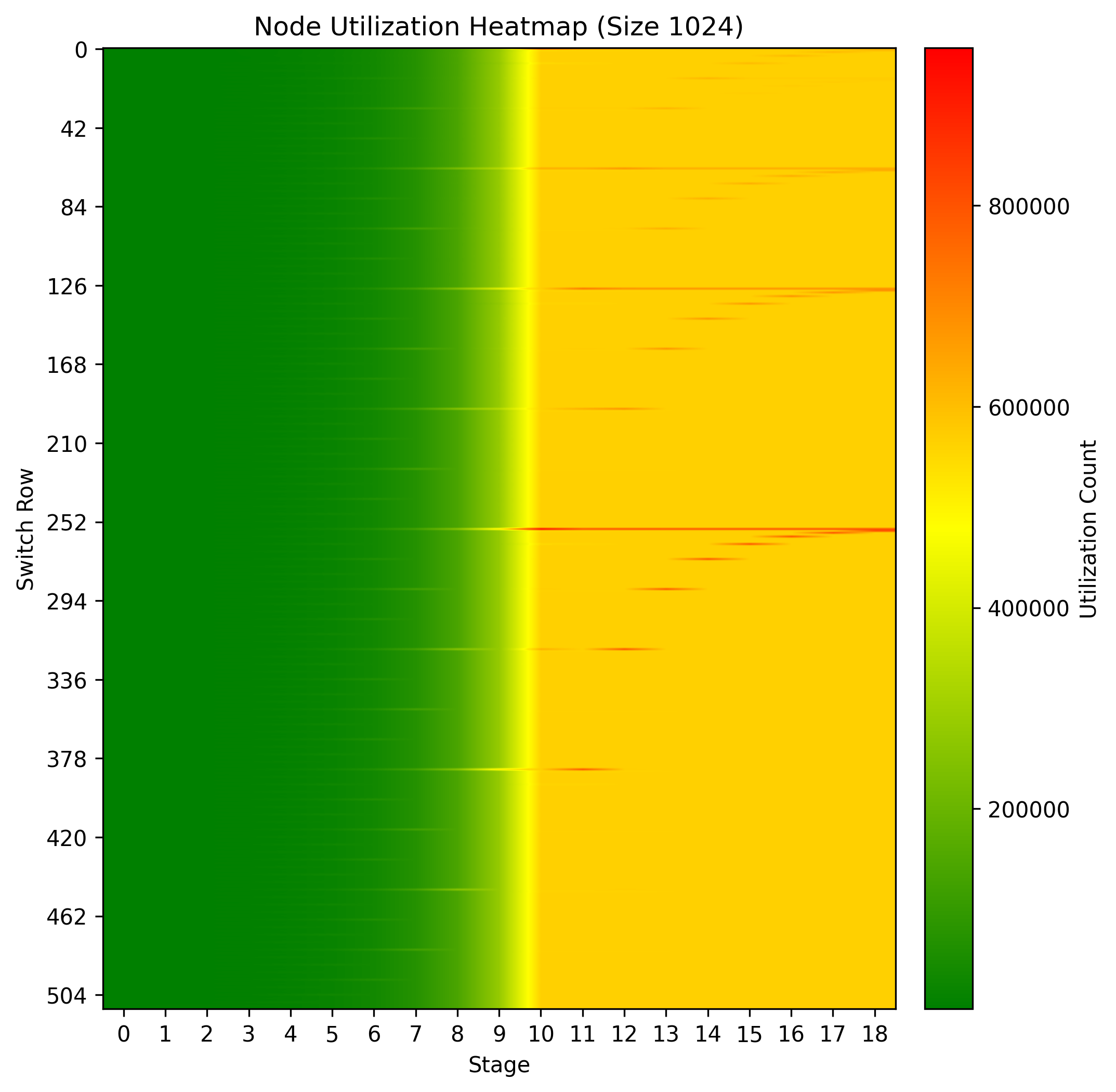}
    \caption{1024$\times$1024 topology}
  \end{subfigure}

  \caption{Node utilization heatmaps for increasing network sizes.}\vspace{-10 pt}
  \label{fig:heatmaps}
\end{figure*}

Finally, Figure \ref{fig:heatmaps} presents route heatmaps for all benchmark tests. As shown, traffic is more concentrated in the second half of the topology. This pattern is expected, as many applications target specific output regions, leading to localized congestion. Despite this, the figure demonstrates that CLAP effectively balances and distributes traffic across the network, even as topology size increases—highlighting its scalability and adaptability.

These results serve to illustrate CLAP's outstanding performance in terms of low latency and scalability. Even for scenarios where conflicts are found, CLAP is able to reroute the transmission and grant a route to requests. This marks an important advance for the deployment of OINs, as the controller aspects are still a big impact on their performance, hindering their benefits on real-life scenarios. Future work passes by the utilization of parallel transmission lines, relying on techniques such as WDM, to increase even further the available bandwidth. Further, cyber-security aspects need to be taken into consideration, and techniques such as \cite{9158389, serios} can be integrated into the design. Finally, quality of life aspects should be integrated, such as noise-aware-routing. 

\section{Conclusion}
\label{sec:con}

This work presented CLAP, an asynchronous and decentralized control architecture for optical integrated networks (OINs) in chip multiprocessors. CLAP addresses key limitations in current OIN controllers—namely, latency, complexity, and scalability—by adopting a modular, clockless design using click-based synchronization. The architecture supports flexible, real-time control without global coordination, making it well-suited for large-scale deployments. Evaluation results confirmed CLAP’s ability to deliver low-latency control and efficient routing across a variety of scenarios, significantly outperforming existing solutions. These findings position CLAP as a compelling control strategy for future high-performance, scalable optical interconnects.

\bibliographystyle{unsrt}
\bibliography{biblio}

@ARTICLE{8036188,
  author={{Z. Guo \textit{et al,}}},
  journal={{Journal of Lightwave Technology}}, 
  title={{16 × 16 Silicon Optical Switch Based on Dual-Ring-Assisted Mach–Zehnder Interferometers}}, 
  year={2018},
  doi={10.1109/JLT.2017.2751562}}

@INPROCEEDINGS{8345961,
  author={{P. Andreades \textit{et al,}}},
  booktitle={{2017 European Conference on Optical Communication (ECOC)}}, 
  title={{Low Latency Parallel Schedulers for Photonic Integrated Optical Switch Architectures in Data Centre Networks}}, 
  year={2017},
  doi={10.1109/ECOC.2017.8345961}}

@ARTICLE{8367741,
  author={{C. A. Thraskias \textit{et al,}}},
  journal={{IEEE Communications Surveys   Tutorials}}, 
  title={{Survey of Photonic and Plasmonic Interconnect Technologies for Intra-Datacenter and High-Performance Computing Communications}}, 
  year={2018},
}

@INBOOK{9228515,
  author={Book},
  booktitle={{Photonic Interconnects for Computing Systems: Understanding and Pushing Design Challenges}}, 
  title={{Interconnects and Data System Throughput}}, 
  year={2017},
  doi={}}

@INPROCEEDINGS{5200638,
author={{W. C. Lo \textit{et al,}}},
booktitle={{Symposium on VLSI Technology}},
title={{TSV and 3D Wafer Bonding Technologies for Advanced Stacking System and Application at ITRI}},
year={2009},
}

@INPROCEEDINGS{4350172,
author={{H. Yang \textit{et al,}}},
booktitle={{International Conference on Photonics in Switching}},
title={{Design of Novel Optical Router Controller and Arbiter Capable of Asynchronous, Variable length Packet Switching}},
year={2006},
}

@INPROCEEDINGS{811768,
author={{M. Renaud \textit{et al,}}},
booktitle={{IEEE Lasers and Electro-Optics Society}},
title={{Transparent Optical Packet Switching: The European ACTS KEOPS Project Approach}},
year={1999},
doi={10.1109/LEOS.1999.811768},
ISSN={1092-8081},}

@INPROCEEDINGS{4458026,
author={{M. Shoaib}},
booktitle={{IEEE International Symposium on Signal Processing and Information Technology}},
title={{Selectively Weighted Multicast Scheduling Designs For Input-Queued Switches}},
year={2007},
doi={10.1109/ISSPIT.2007.4458026},}

@INPROCEEDINGS{6629326,
author={{Z. Li \textit{et al,}}},
booktitle={{IEEE International Symposium on Low Power Electronics and Design}},
title={{ESPN: A Case For Energy-star Photonic-on-Chip Network}},
year={2013},
}

@INPROCEEDINGS{6316424,
author={{H.A. Khouzani \textit{et al,}}},
booktitle={{CSI International Symposium on Computer Architecture and Digital Systems}},
title={{Fully Contention-free Optical NoC Based On Wavelenght Routing}},
year={2012},
}

@INPROCEEDINGS{6391870,
author={{J. Wang \textit{et al,}}},
booktitle={{IEEE International Conference on Computer and Information Technology}},
title={{A Highly Scalable Butterfly-Based Photonic Network-on-Chip}},
year={2012},
}

@inproceedings { fei,
    author={{F. Lou \textit{et al,}}}, 
    booktitle={{IEEE Optical Interconnects Conference}}, 
    title={{Towards a Centralized Controller For Silicon Photonic MZI-based Interconnects}}, 
    year={2015}, 
}

@INPROCEEDINGS{1579859,
author={{S. Tota \textit{et al,}}},
booktitle={{IEEE Workshop on Signal Processing Systems Design and Implementation}}, 
title={{A Multiprocessor Based Packet-switch: Performance Analysis of The Communication Infrastructure}},
year={2005},
}

@INPROCEEDINGS{optical_broadcast,
author={{A.R. Mickelson}},
booktitle={{Custom Integrated Circuits Conference}},
title={{Silicon Photonics For On-chip Interconnections}},
year={2011},
}

@ARTICLE{Mahdi_Survey,
  author={Pasricha, S. and Nikdast, M.},
  journal={IEEE Design \& Test}, 
  title={A Survey of Silicon Photonics for Energy-Efficient Manycore Computing}, 
  year={2020},
  volume={37},
  number={4},
  pages={60-81},
  doi={10.1109/MDAT.2020.2982628}}

@ARTICLE{oin_why_2,
author={{W. J. Dally}},
journal={{http://www.ece.ucdavis.edu/~ocin06/talks/dally.pdf}},
title={{Future Directions for On-Chip Interconnection Networks}},
}

@ARTICLE{JLT_Mahdi, 
author={M. Nikdast and others}, 
journal={{Journal of Lightwave Technology (JLT)}}, 
title={Chip-Scale Silicon Photonic Interconnects: A Formal Study on Fabrication Non-Uniformity}, 
year={2016}, 
volume={34}, 
number={16}, 
pages={3682-3695}, 
ISSN={0733-8724}, 
month={},}

@ARTICLE{eu_cl_2016, 
author={{F. G. de Magalh\~{a}es \textit{et al,}}}, 
journal={{IEEE Communications Letters}}, 
title={{Design and Modelling of a Low-Latency Centralized Controller for Optical Integrated Networks}}, 
year={2016}, 
}

@ARTICLE{1190215,
author={{Y. Liu \textit{et al,}}},
journal={{IEEE Photonics Technology Letters}},
title={{All-Optical Buffering Using Laser Neural Networks}},
year={2003},  
}

@ARTICLE{917489,
author={{T. Sakamoto \textit{et al,}}},
journal={{Electronics Letters}},
title={{Variable Optical Delay Circuit Using Wavelength Converters}},
year={2001},
}

@ARTICLE{736577,
author={{D.K. Hunter \textit{et al,}}},
journal={{Journal of Lightwave Technology }},
title={{Buffering In Optical Packet Switches}},
year={1998},
}

@ARTICLE{6423208,
author={{H. Jia \textit{et al,}}},
journal={{IEEE Photonics Technology Letters}},
title={{Five-Port Optical Router Based on Microring Switches for Photonic Networks-on-Chip}},
year={2013},
}

@ARTICLE{6171943,
author={{J. Chan \textit{et al,}}},
journal={{IEEE/OSA Journal of Optical Communications and Networking}},
title={{Photonic Interconnection Network Architectures Using Wavelength-selective Spatial Routing For Chip-scale Communications}},
year={2012},
}

@article{Li,
 author = {{Z. Li, M. Mohamed \textit{et al,}}},
 title = {{Iris: A Hybrid Nanophotonic Network Design for High-performance and Low-power On-chip Communication}},
 journal = {{Journal of Emerging Technologies in Computing Systems}},
 publisher = {{ACM}},
 year = {2011},
}

@ARTICLE{5447810, 
author={{A. Biberman \textit{et al,}}}, 
journal={{IEEE Photonics Technology Letters}}, 
title={{Broadband Operation of Nanophotonic Router for Silicon Photonic Networks-on-Chip}}, 
year={2010}, 
doi={10.1109/LPT.2010.2047850}, 
ISSN={1041-1135}, 
}

@ARTICLE{optics_are_real_2,
author={{A. Shacham \textit{et al,}}},
journal={{IEEE Transactions on Computers}},
title={{Photonic Networks-on-Chip for Future Generations of Chip Multiprocessors}},
year={2008},
}

@Inbook{optical_low_power,
author= {{I. O'Connor and F. Gaffiot}},
title= {{On-Chip Optical Interconnect for Low-Power}},
bookTitle= {{Ultra Low-Power Electronics and Design}},
year="2004",
publisher="Springer US",
isbn="978-1-4020-8076-0",
doi="10.1007/1-4020-8076-X_2",
url="https://doi.org/10.1007/1-4020-8076-X_2"
}

@Book{spf,
 author = {{B.V. Cherkassky, A. V. Goldberg and T. Radzik}},
 title = {{Shortest paths algorithms: theory and experimental evaluation.}},
 publisher = {Elsevier},
 year = {1996},
 page={129-174}
}

@Book{fdm,
 author = {{C. White}},
 title = {{Data Communications And Computer Networks: A Business User's Approach}},
 publisher = {{Thomson Course Technology}},
 year = {2007},
 }

@TECHREPORT{huawei_wp,
  AUTHOR =        {{Huawei Technologies}},
  TITLE =         {{White Paper - Huawei Observation to NFV}},
  NUMBER =        {399662},
  YEAR  =         {2014},
  AUTHOR1_URL =   {http://www.huawei.com/mediafiles/CBG/PDF/Files/hw_399662.pdf},
  PAGES =         {16},
  URL   =         {http://www.huawei.com/mediafiles/CBG/PDF/Files/hw_399662.pdf}
}

@TECHREPORT{ericsson_wp,
  AUTHOR =        {{Ericsson AB}},
  TITLE =         {{Network Functions Virtualization and Software Management}},
  NUMBER =        {Uen 284 23-3248},
  YEAR  =         {2014},
  AUTHOR1_URL =   {http://www.ericsson.com/res/docs/whitepapers/network-functions-virtualization-and-software-management.pdf},
  PAGES =         {9},
  URL   =         {http://www.ericsson.com/res/docs/whitepapers/network-functions-virtualization-and-software-management.pdf}
}

@ARTICLE{tdm, 
author={{W.P. Boothroyd \textit{et al,}}}, 
journal={{ Transactions of the American Institute of Electrical Engineers}}, 
title={{A Time Division Multiplexing System}}, 
year={1949}, 
}

@INPROCEEDINGS{stacking, 
author={{J. Carson}}, 
booktitle={{IEEE International Conference on Innovative Systems in Silicon}}, 
title={{The Emergence of Stacked 3D Silicon And Its Impact On Microelectronics Systems Integration}}, 
year={1996}, 
}

@ARTICLE{704609,
author={{M.K.Chin \textit{et al,}}},
journal={{Journal of Lightwave Technology}},
title={{Design And Modeling of Waveguide-coupled Single-mode Microring Resonators}},
year={1998},
}

@inproceedings{async19clickdesign,
   author      = {Mardari, Adrian and Jel{\u{c}}icov{\'{a}}, Zuzana and Spars{\o}, Jens},
   title =       "{Design and {FPGA}-implementation of Asynchronous Circuits Using Two-phase Handshaking}",
   booktitle   = {Proc. {IEEE} {I}nternational Symposium on Asynchronous Circuits and Systems {(ASYNC)}},
   year        = {2019},
   month       = {May},
   publisher   = {IEEE Computer Society Press},
   pages       = {9--18},
   doi         = {10.1109/ASYNC.2019.00010}
}

@INPROCEEDINGS{9806198,
  author={De Magalhães, Felipe Göhring and Nikdast, Mahdi and Hessel, Fabiano and Liboiron-Ladouceur, Odile and Nicolescu, Gabriela},
  booktitle={2021 IEEE International Workshop on Rapid System Prototyping (RSP)}, 
  title={HyCo: A Low-Latency Hybrid Control Plane for Optical Interconnection Networks}, 
  year={2021},
  volume={},
  number={},
  pages={50-56},
  doi={10.1109/RSP53691.2021.9806198}}

@INPROCEEDINGS{serios,
  author={De Magalhaes, Felipe G. and Nikdast, Mahdi and Nicolescu, Gabriela},
  booktitle={2023 IEEE 66th International Midwest Symposium on Circuits and Systems (MWSCAS)}, 
  title={Integrated Photonic AI Accelerators Under Hardware Security Attacks: Impacts and Countermeasures}, 
  year={2023},
  volume={},
  number={},
  pages={806-810},
  doi={10.1109/MWSCAS57524.2023.10406049}}

@ARTICLE{9158389,
  author={Chittamuru, Sai Vineel Reddy and Thakkar, Ishan G. and Pasricha, Sudeep and Sri Vatsavai, Sairam and Bhat, Varun},
  journal={IEEE Transactions on Computer-Aided Design of Integrated Circuits and Systems}, 
  title={Exploiting Process Variations to Secure Photonic NoC Architectures From Snooping Attacks}, 
  year={2021},
  volume={40},
  number={5},
  pages={850-863},
  doi={10.1109/TCAD.2020.3014184}}

\end{document}